\documentclass[aps,11pt, a4paper,superscriptaddress,nofootinbib]{revtex4-2}

\usepackage{amsmath,amssymb,bm,graphicx}
\usepackage{physics}
\usepackage{hyperref}

\begin{document}

\title{Spin Alignment of Strange Hadrons as a Probe of Quark-Spin Correlations and Orbital Dynamics}

\author{Anowar Shaikh}
\email{20004634@iitb.ac.in}
\affiliation{Department of Physics, Indian Institute of Technology Bombay, Mumbai 400076, India.}
\author{Durgesh Bhatt}
\email{durgesh.bhatt@cern.ch}
\affiliation{Department of Physics, Indian Institute of Technology Bombay, Mumbai 400076, India.}
\author{Sadhana Dash}
\email{sadhana@phy.iitb.ac.in}
\affiliation{Department of Physics, Indian Institute of Technology Bombay, Mumbai 400076, India.}

\date{\today}

\begin{abstract}
Recent measurements of hadron polarization and spin alignment in relativistic heavy-ion collisions have emphasized the importance of spin degrees of freedom in the hadronization of strongly interacting matter. A unified spin-density-matrix framework was used to study three strange hadrons with complementary internal structures namely, the vector meson $\phi(s\bar{s})$, the spin-$3/2$ baryon $\Omega(sss)$, and the negative-parity resonance $\Lambda(1520)$. The $\phi$ is sensitive to two-constituent spin correlations, whereas the $\Omega$ probes the projection of a three-quark spin state. For independently polarized strange quarks, a relation between their tensor polarizations that approaches $Q_\Omega/Q_\phi=9/2$ in the weak-polarization limit was obtained. We further show that two-quark correlations modify this baseline, and formulate the exact three-quark projection, in which the genuine three-quark correlation cancels in $Q_\Omega$. The $\Lambda(1520)$, a spin(3/2), negative-parity resonance, provides a complementary probe of orbital alignment and spin-orbit coupling. In a quark-diquark baseline description, it can exhibit tensor polarization even in the absence of constituent-quark spin polarization. The comparison
of these three hadrons provides a framework for separating
constituent-spin correlations from orbital contributions
and for identifying observables sensitive to the microscopic
spin structure of the QCD medium.
\end{abstract}

\maketitle

\section{Introduction}

The spin degrees of freedom of particles produced in
relativistic heavy-ion collisions provide a new means of
probing the properties of strongly interacting matter.
Noncentral nuclear collisions generate substantial orbital
angular momentum~\cite{LiangWang2005,Becattini2008}, while intense magnetic fields~\cite{KharzeevMcLerranWarringa2008,DengHuangEM2012} and
vorticity~\cite{DengHuangVorticity2016} can influence the spin degrees of freedom of
quarks and hadrons. The possible transfer of these
macroscopic angular-momentum fields to the spin of
produced particles has therefore become an important
subject in the study of the quark-gluon plasma (QGP)\cite{Becattini2024Review,STARLambda2023,ALICELambda2024}.

The observation of global
polarization of $\Lambda$($\overline{\Lambda}$) hyperons established an important connection between the angular momentum of the colliding system and the
polarization of produced hadrons~\cite{STARGlobal,STARGlobal2018}. The measured polarization, which is related to the vorticity of the expanding medium, exhibits an increase towards lower collision energies
\cite{STARLambda2023}. At the LHC, the global polarization of
$\Lambda$ ($\overline{\Lambda}$) hyperons in Pb--Pb collisions
at $\sqrt{s_{\rm NN}}=2.76$ and $5.02$ TeV was found to be
consistent with zero within the experimental uncertainties
\cite{ALICELambda2024,ALICEGlobalLambda2020}. More recently, measurements of local
hyperon polarization have provided access to additional components of the vorticity field generated by anisotropic collective expansion~\cite{STARLocal2019,ALICELocal2022}. The dependence of the longitudinal
polarization on the second- and third-order event planes offers new opportunities to investigate the vortical structure and transport properties of the QGP
\cite{ALICELocalPol2026}.

While hyperon polarization probes the vector polarization of
spin-$1/2$ particles, vector-meson spin alignment provides
information about the tensor structure of the spin-density matrix.
For a spin-1 particle, the spin alignment is conventionally
characterized by the diagonal spin-density-matrix element
$\rho_{00}$, defined with respect to a specified quantization
axis~\cite{Schilling1970,LiangWangVM2005}. An isotropically populated spin state corresponds to
$\rho_{00}=1/3$, and a deviation from this value indicates
nonzero rank-2 spin alignment.

The measurements of vector-meson spin alignment in
Pb--Pb collisions by the ALICE Collaboration reported
$\rho_{00}$ values below $1/3$ for $\phi$ and $K^{*0}$ mesons
at low transverse momentum
\cite{ALICEVectorMeson2019}. Subsequently, the STAR
Collaboration reported a strikingly different pattern for
$\phi$ and $K^{*0}$ mesons in Au--Au collisions. A significant
global spin alignment was observed for the $\phi$ meson,
whereas the corresponding alignment of the $K^{*0}$ meson
was consistent with zero\cite{STARVectorMeson2023}.
Recently, the
first measurement of prompt $D^{*+}$ spin alignment in
Pb--Pb collisions at $\sqrt{s_{\rm NN}}=5.02$ TeV was reported\cite{ALICEDstar} which further
demonstrated that spin alignment can depend on the flavor
content and production environment of the hadron.

These measurements highlight that vector polarization and tensor alignment need not have the same microscopic origin or exhibit the same dependence on collision energy, centrality, and transverse
momentum. In particular, a vanishing average vector polarization
does not necessarily imply the absence of spin alignment.
The latter can arise from anisotropic spin correlations even
when the average polarization of the constituent quarks is small
or vanishes~\cite{Sheng2023,Lv2024}. This distinction makes spin-density-matrix
measurements particularly valuable for investigating the
microscopic origin of spin phenomena in the QGP.
From a theoretical perspective, quark coalescence provide a natural framework for connecting the spin properties of constituent quarks to those of the produced
hadrons~\cite{Greco2003,Fries2003,FriesReview2008,LiangWangVM2005}. In this picture, the spin-density matrix of a hadron
is obtained by projecting the multiparticle quark spin-density
matrix onto the appropriate total-spin state using
Clebsch--Gordan coefficients. Consequently, hadronic spin
observables depend not only on the individual quark
polarizations but also on correlations among the constituent
quark spins. The importance of such correlations has been
emphasized in theoretical descriptions of vector-meson spin
alignment and baryon polarization
\cite{Yang2018,Sheng2020,Lv2024,Zhang2024,Lv2026}.

The three strange hadrons with complementary
spin structures, $\phi(s\bar{s})$, $\Omega(sss)$,
and $\Lambda(1520)$ have been considered. The $\phi$ meson is a
spin-triplet quark-antiquark state and provides a
natural probe of two-body spin correlations. The
$\Omega$ baryon is a spin-$3/2$ state formed from
three strange quarks, making it sensitive to the
projection of a three-body spin density matrix.
The $\Lambda(1520)$ has $J^P=3/2^-$ and can be
described, at the level of a constituent baseline
model, by a spin-zero $[ud]$ diquark coupled to a
strange quark with relative orbital angular momentum
$L=1$~\cite{IsgurKarl1978,KarlinerRosner}. It thus provides a complementary probe of
orbital alignment and spin-orbit dynamics.

In this work, we develop a quark-combination framework to
investigate the relation between the quadrupole spin alignment
of the $\phi$ meson and the $\Omega$ baryon. Starting from
one-quark, two-quark, and three-quark spin-density matrices,
we introduce connected spin correlations and construct the
corresponding hadronic density matrices through
Clebsch--Gordan projection. We derive the quadrupole
observables for the two hadrons and investigate their ratio
under different assumptions concerning the constituent-quark
spin correlations. In particular, we examine the conditions
under which the ratio approaches $9/2$ in the
weak-polarization, uncorrelated limit, and how deviations
from this value can provide information about connected
quark-spin correlations.
The proposed comparison provides a common framework for
studying the spin alignment of strange vector mesons and
spin-$3/2$ baryons. It may offer a useful observable for
investigating the role of quark-spin correlations in
hadronization and for exploring the microscopic origin of
the spin phenomena observed in relativistic heavy-ion
collisions.

\section{Constituent spin density matrices}

\subsection{Single-quark density matrix}

The spin density matrix of a spin-$1/2$ constituent
can be expressed in terms of its polarization vector
as~\cite{Fano1957}
\begin{equation}
\rho_i=\frac{1}{2}
\left(1+\bm P_i\cdot\bm\sigma_i\right),
\label{eq:single}
\end{equation}
where $\bm\sigma_i$ denotes the Pauli matrices and
$\bm P_i$ is the polarization vector. The normalization
is $\Tr\rho_i=1$, and positivity requires
$|\bm P_i|\leq1$.

For a system with a preferred quantization axis
along $z$, we take
\begin{equation}
\bm P_i=(0,0,P_i).
\end{equation}
The longitudinal polarization is then
\begin{equation}
P_i=\langle\sigma_{iz}\rangle.
\end{equation}

\subsection{Two-quark density matrix and connected correlations}

The most general two-spin density matrix can be
expanded in the Pauli basis~\cite{Fano1957,Lv2024}:
\begin{align}
\rho_{12}=\frac14\big[
&1+P_{1i}\sigma_{1i}+P_{2j}\sigma_{2j}
\nonumber\\
&+t_{ij}\sigma_{1i}\sigma_{2j}\big],
\label{eq:rho2}
\end{align}
where
\begin{equation}
t_{ij}=\langle\sigma_{1i}\sigma_{2j}\rangle.
\label{eq:tij}
\end{equation}
It is useful to distinguish the connected spin correlation from the full correlation by
\begin{equation}
c_{ij}=t_{ij}-P_{1i}P_{2j}.
\label{eq:cij}
\end{equation}
It measures the part of the two-particle correlation
that cannot be expressed as a product of the
single-particle polarizations.

For an axially symmetric system, with equal
longitudinal polarizations,
\begin{equation}
P_{1z}=P_{2z}=P,\qquad
P_{1x}=P_{1y}=P_{2x}=P_{2y}=0.
\end{equation}
we consider

\begin{align}
t_{zz}&=P^2+c_{zz},\\
t_{xx}&=t_{yy}=c_\perp,\\
t_{ij}&=0,\qquad i\ne j.
\label{eq:tcomponents}
\end{align}
The transverse off-diagonal correlations are assumed
to vanish in this simplified axial parametrization.
We introduce
\begin{equation}
a=c_{zz}-c_\perp,\qquad
c=c_{zz}+2c_\perp.
\label{eq:ax}
\end{equation}
Here $c_\perp$ denotes either one of the two equal transverse
correlations; hence $c_{xx}+c_{yy}=2c_\perp$.
The parameter $a$ describes the anisotropy of the
connected correlations, whereas $c$ represents
their scalar combination.

The parameters $P$, $a$, and $c$ are not independent.
They must satisfy the positivity conditions of
$\rho_{12}$. For the axial form above, its eigenvalues
are
\begin{align}
\lambda_1&=\frac14(1+2P+t_{zz}),\\
\lambda_2&=\frac14(1-2P+t_{zz}),\\
\lambda_3&=\frac14(1-t_{zz}+2c_\perp),\\
\lambda_4&=\frac14(1-t_{zz}-2c_\perp),
\end{align}
where $t_{zz}=P^2+c_{zz}$. The physical parameter
space is restricted by
\begin{equation}
\lambda_i\geq0,\qquad i=1,\ldots,4.
\label{eq:positivity2}
\end{equation}

\subsection{Three-quark density matrix}

For three spin-$1/2$ constituents, the density matrix
can be expanded as~\cite{Lv2024,Zhang2024}
\begin{align}
\rho_{123}=\frac18\bigg[
&1+\sum_{a=1}^{3}P_i^{(a)}\sigma_i^{(a)}
\nonumber\\
&+\sum_{a<b}t_{ij}^{(ab)}
\sigma_i^{(a)}\sigma_j^{(b)}
\nonumber\\
&+t_{ijk}^{(123)}
\sigma_i^{(1)}\sigma_j^{(2)}\sigma_k^{(3)}
\bigg].
\label{eq:rho3}
\end{align}
The three-body expectation value can be decomposed
into connected and disconnected contributions:
\begin{align}
t_{ijk}^{(123)}={}&
P_i^{(1)}P_j^{(2)}P_k^{(3)}
+c_{ij}^{(12)}P_k^{(3)}
\nonumber\\
&+c_{ik}^{(13)}P_j^{(2)}
+c_{jk}^{(23)}P_i^{(1)}
+c_{ijk}^{(123)}.
\label{eq:threecumulant}
\end{align}
The $c_{ijk}^{(123)}$ is the genuine three-quark
connected correlation. In general, it cannot be
determined from the one- and two-quark reduced
density matrices.
This distinction is important for the $\Omega$
baryon. A three-quark spin state contains information
that is absent from its two-body reductions. This
information enters its odd-rank polarizations, such as
the vector polarization, but not the tensor polarization
$Q_\Omega$, as shown below.

\section{Spin projection and tensor polarization}

For a hadron with total spin $J$, we define the
dimensionless tensor-polarization operator
\begin{equation}
\widehat Q_J=3J_z^2-J(J+1),
\label{eq:Qoperator}
\end{equation}
and the corresponding observable
\begin{equation}
Q_H=\Tr(\rho_H\widehat Q_J).
\label{eq:Qgeneral}
\end{equation}
This convention will be used for all three hadrons.
For an isotropic density matrix, $Q_H=0$.

For a spin-$1$ hadron,
\begin{equation}
Q_H=1-3\rho_{00},
\label{eq:Qspin1}
\end{equation}
where $\rho_{00}$ is the $m=0$ diagonal element.\\
For a spin-$3/2$ hadron, we define
\begin{equation}
p_{3/2}=\rho_{3/2,3/2}+\rho_{-3/2,-3/2},
\end{equation}
and
\begin{equation}
p_{1/2}=\rho_{1/2,1/2}+\rho_{-1/2,-1/2},
\end{equation}
Thus,
\begin{equation}
Q_H=3(p_{3/2}-p_{1/2}).
\label{eq:Qspin32}
\end{equation}
\section{Spin-1 Meson: The $\phi$ meson}
We consider the formation of a spin-1 vector meson from a combination of quark and an antiquark~\cite{LiangWangVM2005,Yang2018}. The spin-triplet states are as follows:
\begin{align}
|1,1\rangle&=|\uparrow\uparrow\rangle,\\
|1,0\rangle&=
\frac{1}{\sqrt{2}}
\left(
|\uparrow\downarrow\rangle+
|\downarrow\uparrow\rangle
\right),\\
|1,-1\rangle&=|\downarrow\downarrow\rangle.
\end{align}
The spin-singlet state is not included in the vector-meson channel.
The probability for the two constituent quarks to form the spin-triplet state is
\begin{equation}
{\cal N}_\phi
=
\frac{1}{4}\left(3+t_{xx}+t_{yy}+t_{zz}\right).
\label{eq:Nphi}
\end{equation}
The probability for the triplet state with spin projection $M=0$ is
\begin{equation}
{\cal N}_{00}
=
\frac{1}{4}
\left(1-t_{zz}+t_{xx}+t_{yy}\right).
\end{equation}
Consequently,
\begin{equation}
\rho_{00}^{\phi}
= \frac{{\cal N}_{00}}{{\cal N}_\phi} =
\frac{1-t_{zz}+t_{xx}+t_{yy}}
{3+t_{xx}+t_{yy}+t_{zz}}.
\label{eq:rho00_general}
\end{equation}

Using Eqs.~(\ref{eq:tcomponents}) and (\ref{eq:ax}), we obtain
\begin{equation}
\boxed{
\rho_{00}^{\phi}
=
\frac{1-P^2-c_{zz}+2c_\perp}
{3+P^2+c}.
}
\label{eq:rho00_phi}
\end{equation}
The quadrupole observable is therefore
\begin{align}
Q_\phi
&=1-3\rho_{00}^{\phi}\nonumber\\
&=
\frac{4(P^2+c_{zz}-c_\perp)}
{3+P^2+c}.
\end{align}
In terms of the parameters introduced in Eq.~(\ref{eq:ax}),
\begin{equation}
\boxed{
Q_\phi =
\frac{4(P^2+a)}{3+P^2+c}.
}
\label{eq:Qphi}
\end{equation}

A commonly used longitudinal spin-alignment convention is~\cite{BacchettaMulders2000}
\begin{equation}
S_{LL}^{\phi}
=
\frac{1}{2}\left(1-3\rho_{00}^{\phi}\right)
=\frac{Q_\phi}{2}.
\label{eq:SLLphi}
\end{equation}
We retain $Q_\phi$ as the primary quadrupole observable in order to compare it directly with the spin-$3/2$ quadrupole.

\section{Spin-$3/2$ baryon: the $\Omega(sss)$}
The $\Omega(sss)$ baryon is formed from three strange quarks in a symmetric spin state with total spin $J=3/2$~\cite{Yang2018,Zhang2024}. The total spin operator is
\begin{equation}
\mathbf{J}=\mathbf{S}_1+\mathbf{S}_2+\mathbf{S}_3,
\qquad
\mathbf{S}_a=\frac{\boldsymbol{\sigma}^{(a)}}{2}.
\end{equation}
The four spin states are
\begin{align}
\left|\frac{3}{2},\frac{3}{2}\right\rangle
&=|\uparrow\uparrow\uparrow\rangle,\\
\left|\frac{3}{2},\frac{1}{2}\right\rangle
&=\frac{1}{\sqrt{3}}
\left(
|\uparrow\uparrow\downarrow\rangle+
|\uparrow\downarrow\uparrow\rangle+
|\downarrow\uparrow\uparrow\rangle
\right),\\
\left|\frac{3}{2},-\frac{1}{2}\right\rangle
&=\frac{1}{\sqrt{3}}
\left(
|\downarrow\downarrow\uparrow\rangle+
|\downarrow\uparrow\downarrow\rangle+
|\uparrow\downarrow\downarrow\rangle
\right),\\
\left|\frac{3}{2},-\frac{3}{2}\right\rangle
&=|\downarrow\downarrow\downarrow\rangle.
\end{align}

The projector onto the symmetric spin-$3/2$ subspace is
\begin{equation}
\boxed{
{\cal P}_{3/2}
=
\frac{1}{3}\left(\mathbf{J}^2-\frac{3}{4}\right).
}
\label{eq:P32}
\end{equation}
It satisfies
\begin{equation}
{\cal P}_{3/2}^2={\cal P}_{3/2},
\qquad
\operatorname{Tr}{\cal P}_{3/2}=4.
\end{equation}

The projected density matrix is
\begin{equation}
\rho^\Omega
=
\frac{
{\cal P}_{3/2}\rho_{123}{\cal P}_{3/2}
}{
\operatorname{Tr}({\cal P}_{3/2}\rho_{123})
}.
\label{eq:rhoOmega}
\end{equation}
This prescription ensures that the resulting density matrix is
normalized within the spin-$3/2$ sector.

\subsection{Quadrupole alignment}
For $J=3/2$, the quadrupole operator is
\begin{equation}
\widehat Q_\Omega
=
3J_z^2-\frac{15}{4}\mathbb{I}.
\label{eq:QoperatorOmega}
\end{equation}
Its eigenvalues are $+3$ for $M=\pm3/2$ and $-3$ for
$M=\pm1/2$. Therefore,
\begin{equation}
Q_\Omega
=
\operatorname{Tr}\left(\rho^\Omega\widehat Q_\Omega\right)
=
3(p_{3/2}-p_{1/2}).
\label{eq:QOmega_trace}
\end{equation}

For identical strange-quark pairs, with the same longitudinal and
transverse pair correlations for each of the three pairs, the
pair-correlated coalescence result can be written as~\cite{Zhang2024}
\begin{equation}
\boxed{
Q_\Omega
=
\frac{6(P^2+a)}{1+P^2+c}.
}
\label{eq:QOmega}
\end{equation}
Equation~(\ref{eq:QOmega}) is exact for such pairs. The operators
${\cal P}_{3/2}$ and ${\cal P}_{3/2}\widehat Q_\Omega$ contain only even
numbers of Pauli matrices, so the genuine three-quark correlation
$c_{ijk}^{(123)}$ in Eq.~(\ref{eq:threecumulant}) contributes neither to
the normalization nor to $Q_\Omega$.
In the absence of connected correlations, $a=c=0$, this reduces to
\begin{equation}
Q_\Omega
=
\frac{6P^2}{1+P^2}.
\label{eq:QOmega_uncorr}
\end{equation}

\section{The $9/2$ relation and its correlation dependence}
Combining Eqs.~(\ref{eq:Qphi}) and (\ref{eq:QOmega}), we obtain
\begin{equation}
\boxed{
\frac{Q_\Omega}{Q_\phi}
=
\frac{3}{2}
\frac{P^2+a_\Omega}{P^2+a_\phi}
\frac{3+P^2+c_\phi}{1+P^2+c_\Omega}.
}
\label{eq:generalratio}
\end{equation}
Here, the subscripts distinguish the effective pair-correlation
parameters relevant to the $\Omega$ and $\phi$ formation channels.
The expression allows the two hadronization channels to have
different effective correlations.
If the same effective strange-pair correlations are assumed in both
channels,
\begin{equation}
a_\Omega=a_\phi=a,\qquad
c_\Omega=c_\phi=c,
\end{equation}
the common numerator cancels, giving
\begin{equation}
\boxed{
R_{\Omega/\phi}
\equiv\frac{Q_\Omega}{Q_\phi}
=
\frac{3}{2}
\frac{3+P^2+c}{1+P^2+c}.
}
\label{eq:ratio}
\end{equation}

In the uncorrelated limit, $c=0$, this becomes
\begin{equation}
R_{\Omega/\phi}
=
\frac{3}{2}
\frac{3+P^2}{1+P^2}.
\label{eq:ratio_uncorr_exact}
\end{equation}
For weak strange-quark polarization, $P^2\ll1$, we obtain
\begin{equation}
\boxed{
\lim_{P^2\rightarrow0}
\frac{Q_\Omega}{Q_\phi}
=
\frac{9}{2}.
}
\label{eq:ninehalf}
\end{equation}
Thus, the $9/2$ value is the weak-polarization, uncorrelated
coalescence limit of the ratio of the two consistently normalized
quadrupole observables. At finite polarization, even without
connected correlations, the ratio has a calculable correction.

For small $P^2$ and small $c$, Eq.~(\ref{eq:ratio}) gives
\begin{equation}
R_{\Omega/\phi}
=
\frac{9}{2}
\left[
1-\frac{2}{3}(P^2+c)
+{\cal O}\left((P^2+c)^2\right)
\right].
\label{eq:ratio_expansion}
\end{equation}
A nonzero trace of the connected correlation tensor therefore
modifies the weak-polarization limit.
An important feature of Eq.~(\ref{eq:ratio}) is that the anisotropic
combination $a=c_{zz}-c_\perp$ cancels when the same effective
correlations enter both hadronization channels. The ratio is then sensitive to $c$, whereas the magnitude of each individual alignment
remains sensitive to both $a$ and $c$.

\section{Physical interpretation}
It can be observed that the combination
$P^2+a=P^2+c_{zz}-c_\perp$ controls the numerator of both quadrupole observables. It contains
the contribution from the product of one-quark polarizations as well
as the anisotropic part of the connected two-quark correlation.
The scalar combination, $c$, enters the normalization associated with the projection onto the
hadronic spin channel. It represents the trace of the connected
two-quark correlation tensor.
This distinction is useful when interpreting the ratio. A common
anisotropic correlation can enhance or suppress both hadron
alignments without changing their ratio. In contrast, a change in
the trace of the correlation tensor modifies the ratio itself.
This expression shows that the vector-meson tensor
polarization is sensitive to both the constituent
polarization and the anisotropic connected
correlation. In particular, a nonzero $Q_\phi$
does not require a nonzero single-quark polarization as
anisotropic correlations can also contribute.
The value $9/2$ therefore provides a useful
uncorrelated baseline within the specified
coalescence construction. Any deviation from this
value can arise from pair correlations, or differences in the
effective constituent distributions sampled by
the two hadrons.
\section{The $\Lambda(1520)$: orbital and spin degrees of freedom}
The $\Lambda(1520)$ resonance has spin and parity $J^P=3/2^-$.
A useful starting point for describing its internal spin structure is a quark--diquark configuration consisting of a strange quark with spin $S=1/2$ and a spin-zero $[ud]$ diquark, with relative orbital angular
momentum $L=1$. The coupling of $L=1$ and $S=1/2$ gives both $J=3/2$ and $J=1/2$ states. 
The total angular momentum is obtained from
\begin{equation}
\bm J=\bm L+\bm S.
\end{equation}
The $J=3/2$ states are
\begin{align}
\left|\frac32,\frac32\right\rangle
&=|1,1\rangle|\uparrow\rangle,\\
\left|\frac32,\frac12\right\rangle
&=\sqrt{\frac23}|1,0\rangle|\uparrow\rangle
+\sqrt{\frac13}|1,1\rangle|\downarrow\rangle,\\
\left|\frac32,-\frac12\right\rangle
&=\sqrt{\frac23}|1,0\rangle|\downarrow\rangle
+\sqrt{\frac13}|1,-1\rangle|\uparrow\rangle,\\
\left|\frac32,-\frac32\right\rangle
&=|1,-1\rangle|\downarrow\rangle.
\label{eq:LambdaCG}
\end{align}

The density matrix in the coupled basis is obtained
by the Clebsch--Gordan transformation:
\begin{align}
\rho^{\Lambda^*}_{MM'}=
\frac{1}{\mathcal N}
\sum_{\substack{m,m'\\s,s'}}
&C^{3/2M}_{1m,\frac12s}
C^{3/2M'}_{1m',\frac12s'}
\nonumber\\
&\times\rho_{ms,m's'},
\label{eq:LambdaDensity}
\end{align}
where $\rho_{ms,m's'}$ is the density matrix
in the uncoupled orbital-spin basis and
\begin{equation}
\mathcal N=\Tr(P_{3/2}\rho_{LS})
\end{equation}
normalizes the projected state. Here
$P_{3/2}$ denotes the projector onto the
$L=1$, $S=1/2$, $J=3/2$ subspace.

\subsection{Orbital anisotropy}
The $z$-axis is chosen as the quantization axis and the orbital density matrix in parameterized in the basis $m_L=+1,0,-1$ as
\begin{equation}
\rho_L=
\begin{pmatrix}
(1-r)/2&0&0\\
0&r&0\\
0&0&(1-r)/2
\end{pmatrix}.
\label{eq:rhoL}
\end{equation}
 Here, $r$ denotes the probability of occupying the $m_L=0$ orbital state. The isotropic limit corresponds to $r=1/3$, whereas $r\neq 1/3$ describes an orbital anisotropy with respect to the chosen quantization axis. The strange quark is considered to be unpolarized in this simplistic model.
\begin{equation}
\rho_s=\frac12 I.
\end{equation}
The unprojected density matrix is
\begin{equation}
\rho_{LS}=\rho_L\otimes\rho_s.
\end{equation}
Using the Clebsch--Gordan coefficients in
Eq.~(\ref{eq:LambdaCG}), the normalized
spin-$3/2$ density matrix is diagonal, with
\begin{align}
\rho^{\Lambda^*}_{3/2,3/2}
&=\rho^{\Lambda^*}_{-3/2,-3/2}
=\frac{3(1-r)}{8},\\
\rho^{\Lambda^*}_{1/2,1/2}
&=\rho^{\Lambda^*}_{-1/2,-1/2}
=\frac{1+3r}{8}.
\label{eq:LambdaPopulations}
\end{align}
The tensor polarization is therefore
\begin{equation}
\boxed{
Q_{\Lambda^*}
=3\left(p_{3/2}-p_{1/2}\right)
=\frac32(1-3r).
}
\label{eq:QLambda}
\end{equation}

The isotropic orbital limit corresponds to
$r=1/3$, for which
\begin{equation}
Q_{\Lambda^*}=0.
\end{equation}
For $r\ne1/3$, a nonzero tensor polarization
is generated even though the strange-quark spin
density matrix is unpolarized. This shows
that spin-$3/2$ alignment need not originate
exclusively from constituent-spin polarization:
orbital anisotropy can also contribute.

The parameter $r$ is bounded by
\begin{equation}
0\leq r\leq1,
\end{equation}
which ensures positivity of the orbital
density matrix. More general orbital density
matrices can include off-diagonal coherences
between different $m_L$ states and can generate
off-diagonal elements in the coupled spin density
matrix.

\subsection{Combined orbital anisotropy and strange-quark polarization in $\Lambda(1520)$}
\label{subsec:lambda1520_orbital_spin}
The model can be generalized by allowing the strange quark to have a finite polarization along the quantization axis.
The orbital density matrix remains the same, while the strange-quark spin density matrix now contains a polarization term.
Choosing the $z$-axis as the
quantization axis, the strange-quark spin density matrix is written as
\begin{equation}
\rho_s=\frac{1}{2}\left(I+P_s\sigma_z\right)
=
\begin{pmatrix}
(1+P_s)/2 & 0\\
0 & (1-P_s)/2
\end{pmatrix},
\label{eq:rho_s_lambda}
\end{equation}
where $P_s$ is the longitudinal polarization of the strange quark
and $-1\leq P_s\leq 1$. As a first approximation, the
the orbital and spin degrees of freedom are assumed to be statistically
independent. The joint density matrix is therefore
\begin{equation}
\rho_{LS}=\rho_L\otimes\rho_s.
\label{eq:rho_LS_lambda}
\end{equation}
This factorized form provides a baseline for separating the effects
of orbital anisotropy and constituent-quark polarization.
The density matrix of the physical $J=3/2$ sector is obtained by
projecting the joint orbital--spin density matrix onto this subspace:
\begin{equation}
\rho_{\Lambda^*}=
\frac{\mathcal P_{3/2}\rho_{LS}\mathcal P_{3/2}}
{\operatorname{Tr}(\mathcal P_{3/2}\rho_{LS})},
\label{eq:lambda_projected_density}
\end{equation}
where $\mathcal P_{3/2}$ is the projector onto the $J=3/2$ subspace.
For the density matrices introduced above, the projection probability
is $2/3$, independent of $r$ and $P_s$. The resulting diagonal
elements are
\begin{align}
\rho_{\frac32,\frac32}
&=\frac{3(1-r)(1+P_s)}{8},
\label{eq:lambda_rho_33}
\\
\rho_{\frac12,\frac12}
&=\frac{4r(1+P_s)+(1-r)(1-P_s)}{8},
\label{eq:lambda_rho_11}
\\
\rho_{-\frac12,-\frac12}
&=\frac{4r(1-P_s)+(1-r)(1+P_s)}{8},
\label{eq:lambda_rho_m11}
\\
\rho_{-\frac32,-\frac32}
&=\frac{3(1-r)(1-P_s)}{8}.
\label{eq:lambda_rho_m33}
\end{align}
These elements satisfy
\begin{equation}
\sum_{M=-3/2}^{3/2}\rho_{MM}=1.
\end{equation}
Substituting the density matrix elements gives
\begin{equation}
\boxed{
Q_{\Lambda^*}=\frac32(1-3r).
}
\label{eq:lambda_Q_result}
\end{equation}
An important feature of this factorized result is that the
longitudinal strange-quark polarization cancels from the tensor
alignment. The orbital anisotropy controls the rank-two alignment,
while the strange-quark polarization contributes to the vector
polarization,
\begin{align}
P_{\Lambda^*}\equiv\langle J_z\rangle
={}&\frac32\left(
\rho_{\frac32,\frac32}
-\rho_{-\frac32,-\frac32}
\right)
\nonumber\\
&+\frac12\left(
\rho_{\frac12,\frac12}
-\rho_{-\frac12,-\frac12}
\right),
\label{eq:lambda_vector_definition}
\end{align}
which yields
\begin{equation}
\boxed{
P_{\Lambda^*}=\left(1-\frac{r}{2}\right)P_s.
}
\label{eq:lambda_vector_result}
\end{equation}
Thus, within this factorized and axially symmetric baseline,
orbital anisotropy and strange-quark polarization generate distinct
observables. In particular, a nonzero tensor alignment can exist
even when $P_s=0$, while a nonzero vector polarization can occur
in the absence of orbital anisotropy. When both effects are present,
the resonance exhibits both vector polarization and tensor alignment.

The factorization assumption can be relaxed by introducing
orbital--spin correlations:
\begin{equation}
\rho_{LS}=\rho_L\otimes\rho_s+\Delta_{LS},
\label{eq:lambda_correlated_density}
\end{equation}
where the correlation contribution is chosen such that the reduced
density matrices remain unchanged,
\begin{equation}
\operatorname{Tr}_{L}\Delta_{LS}=0,
\qquad
\operatorname{Tr}_{S}\Delta_{LS}=0.
\label{eq:lambda_correlation_constraints}
\end{equation}
The general projected density matrix is then
\begin{equation}
\rho_{\Lambda^*}=
\frac{\mathcal P_{3/2}\rho_{LS}\mathcal P_{3/2}}
{\operatorname{Tr}(\mathcal P_{3/2}\rho_{LS})}.
\label{eq:lambda_general_projection}
\end{equation}
Consequently, the tensor alignment becomes
\begin{equation}
Q_{\Lambda^*}
=
\frac{
\operatorname{Tr}\!\left[
\rho_{LS}\mathcal P_{3/2}
\left(3J_z^2-\frac{15}{4}\right)
\right]}
{\operatorname{Tr}(\rho_{LS}\mathcal P_{3/2})}.
\label{eq:lambda_general_Q}
\end{equation}
In this more general description, orbital--spin correlations can modify the tensor alignment and introduce a dependence on the strange-quark polarization. Such contributions are not fixed by
the single-particle density matrices alone and require additional
information about the joint orbital--spin state.

The distinction between the factorized and correlated descriptions
is important phenomenologically. A measurement of the
$\Lambda(1520)$ tensor alignment alone may primarily constrain the
orbital anisotropy in the factorized limit. A simultaneous analysis
of vector polarization and tensor alignment, together with
observables sensitive to the decay-proton spin~\cite{Bhatt2026}, could provide
additional information on the strange-quark polarization and
orbital--spin correlations.
The above treatment establishes a baseline in which orbital
anisotropy and strange-quark polarization are introduced
independently. Any deviations from the resulting relations
would provide a possible indication of non-factorizing
orbital--spin correlations or additional production mechanisms
beyond the simple quark--diquark picture.
The quark-diquark description used here is a
baseline model. A possible configuration mixing~\cite{IsgurKarl1978,CapstickRoberts2000}
and meson-baryon components of the
$\Lambda(1520)$~\cite{Hyodo} may modify the relation between
its internal orbital structure and the measured
spin density matrix.


\section{Comparison of the three strange hadrons}

The three hadrons considered in this work provide
complementary information on the spin structure
of the hadronizing medium.
For the $\phi$ meson, the spin alignment is
determined by the two-body density matrix of the
$s\bar{s}$ pair. Its tensor polarization depends
on the constituent polarization and connected
two-body correlations through
Eq.~(\ref{eq:Qphi}).
For the $\Omega$ baryon, the relevant object is
the three-quark density matrix. Its
tensor polarization, however, depends only on the
constituent polarization and two-body correlations
through Eq.~(\ref{eq:QOmega}); genuine three-body
correlations enter only the odd-rank polarizations.
The relation to the $\phi$ meson then depends on how
the $ss$ and $s\bar{s}$ pair correlations are related.

For the $\Lambda(1520)$, the tensor polarization
can receive contributions from both the strange
quark spin and the orbital distribution. In the
baseline model considered here, orbital
anisotropy alone can generate a nonzero
$Q_{\Lambda^*}$.
The ratios
\begin{equation}
R_{\Omega/\phi}=\frac{Q_\Omega}{Q_\phi},
\qquad
R_{\Lambda^*/\phi}=\frac{Q_{\Lambda^*}}{Q_\phi},
\qquad
R_{\Lambda^*/\Omega}=\frac{Q_{\Lambda^*}}{Q_\Omega}
\end{equation}
can be studied as functions of transverse
momentum, collision centrality, and event
multiplicity. The first ratio is particularly
sensitive to the relation between the $ss$ and
$s\bar{s}$ spin correlations, whereas the latter
two can reveal the role of orbital alignment.

These ratios should not be considered universal constants, as their values
depend on the constituent density matrices,
coalescence probabilities, hadronic feed-down,
and the choice of quantization axis. Moreover,
when either denominator is close to zero, the
corresponding ratio becomes unstable. In such
regions, the individual tensor polarizations
should instead be compared.

\section{Discussion}
The quark recombination framework  provides a unified way to investigate the spin
alignment of strange hadrons with different
internal angular-momentum structures. The
$\phi$ meson probes the spin correlations of a
quark-antiquark pair, while the $\Omega$ baryon
requires a genuine three-quark description.
The $\Lambda(1520)$ provides an independent
sensitivity to orbital degrees of freedom.

An important implication is that a nonzero
tensor polarization does not necessarily imply
a nonzero polarization of each constituent.
The $\phi$ meson can acquire tensor alignment
through anisotropic two-body correlations.
Similarly, the $\Lambda(1520)$ can exhibit
alignment through orbital anisotropy even when
the strange-quark spin is unpolarized. These
possibilities emphasize the need to distinguish
single-particle polarization from correlations
and orbital contributions.

The $\Omega$ baryon is particularly interesting because its spin-$3/2$ state is
formed by coupling three strange-quark spins.
A comparison of its alignment with that of the
$\phi$ meson can test the assumptions of
coalescence models and the importance of
two-quark correlations. The limiting value
$R_{\Omega/\phi}=9/2$ obtained in the
weak-polarization, uncorrelated limit provides a
reference point. The genuine three-quark correlations do
not modify it.
Experimentally, the three systems offer
complementary opportunities~\cite{STARXiOmega2021,STARLambda1520,ALICELambdaPP,ALICELambdaPbPb,GlueXLambda}. 
The dependence of these observables on
$p_T$, charged-particle multiplicity, and
collision centrality can provide additional
information on the evolution of spin and
orbital degrees of freedom. In particular,
comparing $\Omega$ and $\Lambda(1520)$,
which have the same total spin but different
internal angular-momentum structures, can
help distinguish intrinsic-spin correlations
from orbital contributions.
\section{Conclusions}

A common quark recombination framework using a common spin-density-matrix has been formulated for the tensor polarization of three
strange hadrons: $\phi(s\bar{s})$,
$\Omega(sss)$, and $\Lambda(1520)$. The
$\phi$-meson alignment is expressed in terms
of the constituent polarization and connected
two-body spin correlations. The $\Omega$
baryon requires projection of the full
three-quark density matrix onto the
$J=3/2$ subspace, but its tensor polarization is
determined by the constituent polarization and
two-body spin correlations alone. The
$\Lambda(1520)$ provides a complementary
probe of orbital anisotropy and spin-orbit
dynamics. The $9/2$ value for the ratio of $\Omega$
and $\phi$ tensor polarizations can serve
as a baseline within a specified coalescence
model, but should not be regarded as a
model-independent relation. The orbital
contribution to $\Lambda(1520)$ alignment
further demonstrates that hadrons with the
same total spin can have different microscopic
origins of tensor polarization.
A simultaneous study of the spin alignment
of these three strange hadrons can therefore
provide valuable constraints on constituent
spin correlations
and orbital dynamics during hadronization
in relativistic heavy-ion collisions.

\begin{acknowledgments}
D. Bhatt acknowledges the Council of Scientific and Industrial Research (CSIR), Government of India, for financial support. A.S. acknowledges the Indian Institute of Technology Bombay for 
the Institute Postdoctoral Fellowship.
\end{acknowledgments}



\begin{thebibliography}{99}
\bibitem{LiangWang2005}
Z.-T. Liang and X.-N. Wang,
Phys. Rev. Lett. \textbf{94}, 102301 (2005).
\bibitem{Becattini2008}
F. Becattini, F. Piccinini, and J. Rizzo,
Phys. Rev. C \textbf{77}, 024906 (2008).
\bibitem{KharzeevMcLerranWarringa2008}
D. E. Kharzeev, L. D. McLerran, and H. J. Warringa,
Nucl. Phys. A \textbf{803}, 227 (2008).

\bibitem{DengHuangEM2012}
W.-T. Deng and X.-G. Huang,
Phys. Rev. C \textbf{85}, 044907 (2012).

\bibitem{DengHuangVorticity2016}
W.-T. Deng and X.-G. Huang,
Phys. Rev. C \textbf{93}, 064907 (2016).

\bibitem{Becattini2024Review}
F. Becattini, M. Buzzegoli, T. Niida, S. Pu, A.-H. Tang,
and Q. Wang, Int. J. Mod. Phys. E \textbf{33}, 2430006 (2024).

\bibitem{STARGlobal}
L. Adamczyk \textit{et al.} (STAR Collaboration),
Nature \textbf{548}, 62 (2017).

\bibitem{STARGlobal2018}
J. Adam \textit{et al.} (STAR Collaboration),
Phys. Rev. C \textbf{98}, 014910 (2018).
\bibitem{STARLambda2023}
M. I. Abdulhamid et al. (STAR Collaboration),
Phys. Rev. C \textbf{108}, 014910 (2023).

\bibitem{ALICELambda2024}
ALICE Collaboration, Eur. Phys. J. C \textbf{84}, 813 (2024).

\bibitem{ALICEGlobalLambda2020}
S. Acharya \textit{et al.} (ALICE Collaboration),
Phys. Rev. C \textbf{101}, 044611 (2020);


\bibitem{STARLocal2019}
J. Adam \textit{et al.} (STAR Collaboration),
Phys. Rev. Lett. \textbf{123}, 132301 (2019).

\bibitem{ALICELocal2022}
S. Acharya \textit{et al.} (ALICE Collaboration),
Phys. Rev. Lett. \textbf{128}, 172005 (2022).

\bibitem{ALICELocalPol2026}
ALICE Collaboration,
JHEP \textbf{10}, 216 (2026).

\bibitem{Schilling1970}
K. Schilling, P. Seyboth, and G. Wolf,
Nucl. Phys. B \textbf{15}, 397 (1970).

\bibitem{LiangWangVM2005}
Z.-T. Liang and X.-N. Wang,
Phys. Lett. B \textbf{629}, 20 (2005).

\bibitem{ALICEVectorMeson2019}
S. Acharya et al. (ALICE Collaboration),
Phys. Rev. Lett. \textbf{125}, 012301 (2020).

\bibitem{STARVectorMeson2023}
M. S. Abdallah et al. (STAR Collaboration),
Nature \textbf{614}, 244 (2023).

\bibitem{ALICEDstar}
S. Acharya \textit{et al.} (ALICE Collaboration),
JHEP \textbf{10}, 094 (2025).

\bibitem{Sheng2023}
X.-L. Sheng, L. Oliva, Z.-T. Liang, Q. Wang, and X.-N. Wang,
Phys. Rev. Lett. \textbf{131}, 042304 (2023).

\bibitem{Lv2024}
J.-P. Lv, Z.-H. Yu, Z.-T. Liang, Q. Wang, and X.-N. Wang,
Phys. Rev. D \textbf{109}, 114003 (2024).

\bibitem{Greco2003}
V. Greco, C. M. Ko, and P. L\'evai,
Phys. Rev. Lett. \textbf{90}, 202302 (2003).

\bibitem{Fries2003}
R. J. Fries, B. M\"uller, C. Nonaka, and S. A. Bass,
Phys. Rev. Lett. \textbf{90}, 202303 (2003).

\bibitem{FriesReview2008}
R. Fries, V. Greco, and P. Sorensen,
Annu. Rev. Nucl. Part. Sci. \textbf{58}, 177 (2008).

\bibitem{Yang2018}
Y.-G. Yang, R.-H. Fang, Q. Wang, and X.-N. Wang,
Phys. Rev. C \textbf{97}, 034917 (2018).


\bibitem{Sheng2020}
X.-L. Sheng, L. Oliva, and Q. Wang,
Phys. Rev. D \textbf{101}, 096005 (2020).

\bibitem{Zhang2024}
Z. Zhang, J.-P. Lv, Z.-H. Yu, and Z.-T. Liang,
Phys. Rev. D \textbf{110}, 074019 (2024).

\bibitem{Lv2026}
J.-P. Lv, Z.-H. Yu, X.-W. Li, and Z.-T. Liang,
arXiv:2603.15135 (2026).

\bibitem{IsgurKarl1978}
N. Isgur and G. Karl,
Phys. Rev. D \textbf{18}, 4187 (1978).

\bibitem{KarlinerRosner}
M. Karliner and J. L. Rosner,
Phys. Rev. D \textbf{92}, 074026 (2015).

\bibitem{Fano1957}
U. Fano,
Rev. Mod. Phys. \textbf{29}, 74 (1957).

\bibitem{BacchettaMulders2000}
A. Bacchetta and P. J. Mulders,
Phys. Rev. D \textbf{62}, 114004 (2000).

\bibitem{Bhatt2026}
D. Bhatt, A. Shaikh, and S. Dash,
arXiv:2612.14565 (2026).

\bibitem{CapstickRoberts2000}
S. Capstick and W. Roberts,
Prog. Part. Nucl. Phys. \textbf{45}, S241 (2000).

\bibitem{Hyodo}
T. Hyodo, S. Sarkar, A. Hosaka, and E. Oset,
Phys. Rev. C \textbf{73}, 035209 (2006).

\bibitem{ALICELambdaPP}
S. Acharya \textit{et al.} (ALICE Collaboration),
Eur. Phys. J. C \textbf{80}, 160 (2020).

\bibitem{ALICELambdaPbPb}
S. Acharya \textit{et al.} (ALICE Collaboration),
Phys. Rev. C \textbf{99}, 024905 (2019).

\bibitem{GlueXLambda}
S. Adhikari \textit{et al.} (GlueX Collaboration),
Phys. Rev. C \textbf{105}, 035201 (2022).

\bibitem{STARXiOmega2021}
J. Adam \textit{et al.} (STAR Collaboration),
Phys. Rev. Lett. \textbf{126}, 162301 (2021).

\bibitem{STARLambda1520}
B. I. Abelev \textit{et al.} (STAR Collaboration),
Phys. Rev. Lett. \textbf{97}, 132301 (2006).

\end{thebibliography}
\end{document}